\documentclass{elsarticle}%
\usepackage[a4paper,margin=2.5cm]{geometry}
\usepackage{amsmath,amssymb,amsthm}
\usepackage{booktabs}
\usepackage{url}

\newtheorem{theorem}{Theorem}
\newtheorem{lemma}[theorem]{Lemma}
\newtheorem{proposition}[theorem]{Proposition}
\newtheorem{corollary}[theorem]{Corollary}
\theoremstyle{definition}
\newtheorem{example}{Example}
\newtheorem{definition}[theorem]{Definition}
\theoremstyle{remark}
\newtheorem{remark}[theorem]{Remark}

\newcommand{\F}{\mathbb{F}_2}
\newcommand{\cost}{\operatorname{QC}}

\newcommand{\NOT}{\mathrm{NOT}}
\newcommand{\CNOT}{\mathrm{CNOT}}
\newcommand{\Per}{\mathrm{Per}}
\newcommand{\Toff}{\mathrm{T}}
\newcommand{\id}{\mathrm{id}}
\newcommand{\sgn}{\operatorname{sgn}}

\title{QC-optimal reversible circuits for $n\ge 4$ use at most one maximal Toffoli gate}
\date{}

\author[1]{Krzysztof Podlaski%
}
\ead{krzysztof.podlaski@uni.lodz.pl}
\author[1]{Kamil Szczepanik}
\ead{kamil.szczepanik@edu.uni.lodz.pl}

\affiliation[1]{organization={Department of Intelligent Systems, University of Lodz},
addressline={Pomorska 149/153},
postcode={90-236},
city={Lodz},
country={Poland}}

\begin{document}

\begin{abstract}
Reversible circuits are a basic building block of low-energy computing and of quantum computation, and their quality is
commonly measured by the quantum cost (QC). On $n$ lines the most expensive gate of the usual libraries is the maximal
Toffoli gate, with $n-1$ control lines. For $n\ge 4$ it is also the only gate that is an odd permutation, so every
circuit of an odd function contains at least one such gate, while every even function can be realised without it. We
prove that optimal circuits contain no more maximal gates than this parity argument requires: for every $n\ge 4$, every
QC-optimal circuit contains no maximal Toffoli gate if the realised function is
even, and exactly one if it is odd. The proof reduces the statement to a bound on the cost of a product of two
transpositions, established by explicit constructions for $n\ge 6$ and, for $n=4$ and $n=5$, by explicit circuits for all cases,
each checked by an independent program. We also show that for $n\ge 7$ optimal circuits contain no non-maximal Toffoli gate
with more than four control lines. Consequently, an exact synthesis algorithm may discard every candidate circuit with
two maximal gates.
\end{abstract}
\maketitle

\section{Introduction}\label{sec:intro}

Reversible computing is one of the candidate approaches to reducing the energy consumption of computation
\cite{Frank2017, DeBenedictis2017, Conte2017, Hayashi2017}. A logically reversible operation loses no information, and
hence avoids the energy dissipation that Landauer's principle associates with erasing a bit \cite{Landauer1961,
Bennett1973}. Reversible logic is also an inherent part of quantum computing: the evolution of a closed quantum system
is unitary and hence invertible, and the classical parts of quantum algorithms, such as oracles and arithmetic
circuits, are realised as reversible functions built from NOT, CNOT and Toffoli gates \cite{Nielsen2010}.

Synthesis, i.e.\ mapping a reversible function to a sequence of gates, is a hard combinatorial problem, and most
synthesis methods produce circuits that are not optimal \cite{Saeedi2013, DeBrugiere2021, Paler2022}. Exact methods,
such as symbolic reachability analysis \cite{Hung2006}, exhaustive enumeration of optimal circuits
\cite{Golubitsky2011} or A* search with admissible heuristics \cite{Hart1968}, find provably optimal circuits, but only
for small numbers of lines, because the search space grows very fast. Structural facts about optimal circuits are
therefore valuable for two reasons: they describe what optimal circuits look like, and they allow an exact search to
discard large parts of the search space without losing optimality.

The cost of a circuit is commonly measured by its quantum cost (QC), the number of elementary quantum gates needed to
realise it \cite{Barenco1995, Maslov2003}. In this measure a Toffoli gate with many control lines is expensive: the
gate acting on $k\ge 2$ lines costs $2^k-3$. The most expensive gate on $n$ lines is the \emph{maximal} Toffoli gate, whose
$n-1$ control lines occupy all lines except the target. This gate is special also for another reason. For $n\ge 4$ it
is the only gate of the usual libraries that is an odd permutation of the rows of the truth table \cite{Toffoli1980,
Shende2003}; therefore every circuit of an odd function contains at least one maximal gate. Conversely, every even
function can be realised without maximal gates \cite[Theorem~12]{Shende2003}. These results concern existence. A
priori, an optimal circuit of an even function could still contain two maximal gates, if that happened to be cheaper
than avoiding them.

In this paper we show that this never happens. For every $n\ge 4$, every QC-optimal circuit contains no maximal gate if the function is even, and exactly one if it is odd
(Theorem~\ref{thm:main}). The proof reduces the statement to a single condition: a maximal gate composed with any
transposition of two rows must cost less than two maximal gates (Lemma~\ref{lem:exchange}). Such a product is a 3-cycle
or a product of two disjoint transpositions, and for $n\ge 6$ we bound its cost by explicit circuits built from affine
normalisations and gates with $n-2$ controls. For $n=4$ and $n=5$ the condition is established by explicit circuits for all cases, each checked by an independent
program. In addition, for $n\ge 7$ no optimal circuit contains a non-maximal Toffoli gate with
more than four control lines (Theorem~\ref{thm:large}).

\section{Reversible logic}\label{sec:prelim}

\begin{definition}[Reversible function]\label{def:rev_fun}
  Let $\F=\{0,1\}$ be the two-element field, with addition $\oplus$ (XOR) and multiplication $\wedge$ (AND), and let
  $\F^n=\{0,1\}^n$. A mapping $\pi:\F^n\rightarrow\F^n$ is called an $n\times n$ reversible function if it is bijective.
\end{definition}

A reversible function has many representations; in this paper we mostly use its truth table. Fix a bijection between
$\F^n$ and $\{0,\dots,2^n-1\}$ and use the same letter for a vector $x=(x_1,\dots,x_n)$ of signals on the $n$
lines and for its number. The \emph{truth table} of an $n\times n$ reversible function $\pi$ is the vector
\[
  [\pi(0),\pi(1),\dots,\pi(2^n-1)];
\]
its index $x$ is called a \emph{row}, and the entry $\pi(x)$ is the output in row $x$.
For simplicity, we will write $\pi:=[\pi(0),\pi(1),\dots,\pi(2^n-1)]$.
Since $\pi$ is bijective, the
entries are exactly the numbers $0,\dots,2^n-1$, each once; conversely, every vector with this property is the truth
table of exactly one reversible function. Hence an $n\times n$ reversible function is the same as a permutation of the
rows, and we use both terms interchangeably. The identity function is $\id:=[0,1,\dots,2^n-1]$.

\begin{example}
With the binary encoding $x=\sum_{j=1}^{n}x_j2^{\,n-j}$ ($x_1$ is the most significant bit), negating the first bit
of a $3$-bit input, $(x_1,x_2,x_3)\mapsto(x_1\oplus1,x_2,x_3)$, gives the reversible function with truth table
$[4,5,6,7,0,1,2,3]$.
\end{example}

For reversible functions $\pi,\rho$ we write $\pi\rho:=\pi\circ\rho$, i.e.\ $(\pi\rho)(x)=\pi(\rho(x))$; thus $\rho$
acts first.

\begin{definition}[Transposition]\label{def:transposition}
A \emph{transposition} is a reversible function whose truth table is obtained from the truth table of $\id$ by
exchanging the entries in two distinct rows and leaving all other entries unchanged.
\end{definition}

\begin{example}
Let $x$ and $y$ be two distinct rows. The transposition $\tau_{x,y}$ exchanges the entries in rows $x$ and $y$, leaving all other entries unchanged:
\[
  \tau_{x,y}(z) = \left\{
\begin{array}{ll}
  y & \text{if } z=x\\
  x & \text{if } z=y\\
  z & \text{if } z\neq x \text{ and } z\neq y
\end{array}\right.
\]
Clearly $\tau_{x,y}=\tau_{y,x}$ and $\tau_{x,y}$ is self-inverse.
\end{example}

\begin{example}
For $n=3$, $\tau_{1,6}:=[0,6,2,3,4,5,1,7]$.
\end{example}

\begin{remark}[Composition with a transposition]\label{rem:transposition_rows}
Composing with a transposition on the right exchanges rows, and on the left exchanges values. Let $\pi$ be a
reversible function, let $x$ and $y$ be two distinct rows, and let $\tau_{x,y}$ be the transposition that exchanges the
entries in rows $x$ and $y$. The truth table of
$\pi\tau_{x,y}$ is the truth table of $\pi$ with the entries in rows $x$ and $y$ exchanged, whereas the truth table of
$\tau_{x,y}\pi$ is the truth table of $\pi$ in which the values $x$ and $y$ are exchanged. For example, for
$\pi:=[4,5,6,7,0,1,2,3]$,
\[
  \pi\tau_{0,3}:=[7,5,6,4,0,1,2,3],\qquad \tau_{0,3}\pi:=[4,5,6,7,3,1,2,0].
\]
\end{remark}

\begin{remark}[Conjugate of a transposition]\label{rem:conj_transposition}
Let $\beta$ be a reversible function, let $x$ and $y$ be two distinct rows, and let $\tau_{x,y}$ be the
transposition that exchanges the entries in rows $x$ and $y$. Then $\beta^{-1}\tau_{x,y}\beta$ is the transposition
$\tau_{\beta^{-1}(x),\,\beta^{-1}(y)}$ that exchanges the entries in rows $\beta^{-1}(x)$ and $\beta^{-1}(y)$:
\[
  \beta^{-1}\tau_{x,y}\,\beta=\tau_{\beta^{-1}(x),\,\beta^{-1}(y)}.
\]
Indeed, the left-hand side maps $\beta^{-1}(x)\mapsto x\mapsto y\mapsto\beta^{-1}(y)$ and $\beta^{-1}(y)\mapsto
\beta^{-1}(x)$. Every row $z\notin\{\beta^{-1}(x),\beta^{-1}(y)\}$ satisfies $\beta(z)\notin\{x,y\}$, so
$\tau_{x,y}$ does not change $\beta(z)$ and the left-hand side maps $z$ to itself. Hence its truth table differs from
that of $\id$ exactly in the rows $\beta^{-1}(x)$ and $\beta^{-1}(y)$, whose entries are exchanged. In particular, a
conjugate of a transposition is a transposition.
\end{remark}

A reversible function can be represented by a reversible circuit; all operations in this circuit have to be reversible at every intermediate step, and these steps are called reversible gates. Moreover, every reversible circuit and gate has exactly the same number of input and output lines; a reversible gate acting on $n$ lines realises an $n\times n$ reversible function and is called an \emph{$n\times n$ reversible gate}. One of the most common gate libraries is called MCT and contains the family of multiple-control Toffoli gates.

\begin{definition}[Toffoli gate]\label{def:toffoli_gate}
Let $1\le k\le n$, let $l_1,\dots,l_{k-1}\in\{1,\dots,n\}$ be pairwise distinct line numbers, called the control lines, and let $t\in\{1,\dots,n\}$, called the target line, be different from all control lines.
The \emph{Toffoli gate} $\Toff_k(l_1,\dots,l_{k-1};t)$ is the mapping $\F^n\to\F^n$, $(x_1,\dots,x_n)\mapsto(y_1,\dots,y_n)$, where
\begin{equation}\label{eq:toff_gate}
  y_j = x_j \quad (j\ne t), \qquad
  y_t = x_t \oplus (x_{l_1}\wedge\cdots\wedge x_{l_{k-1}}),
\end{equation}
and the empty conjunction ($k=1$) equals $1$.
\end{definition}

Since $\wedge$ is commutative, the order of the control lines does not matter; in figures and examples we usually take $t=n$ and $l_j=j$.

\begin{remark}[Reversibility of Toffoli gates]
  A Toffoli gate $\Toff_k$ is self-inverse. Thus, applying the same gate $\Toff_k$ twice in succession gives the identity transformation.
\end{remark}

We can identify a few well-known special cases in the family of Toffoli-type gates; each of them changes only the bit on the target line $t$:
\begin{description}
  \item[NOT gate] $\NOT(t) = \Toff_1(\,;t)$%
  ;
  \item[CNOT gate] $\CNOT(l_1;t) = \Toff_2(l_1;t)$%
  ;
  \item[Standard Toffoli gate] $\mathrm{TOFF}(l_1,l_2;t) = \Toff_3(l_1,l_2;t)$%
  .
\end{description}

\begin{lemma}[Universality of Toffoli gates]\label{lemma:tof_universality}
  Every reversible $n\times n$ function can be built using only multiple-control Toffoli gates, without ancilla lines.
\end{lemma}

\begin{proof}
  The proof of this lemma is well known in the literature \cite{Toffoli1980, Shende2003}.
\end{proof}

\begin{definition}[Reversible circuit]\label{def:rev_circuit}
A circuit $C$ is a finite sequence $C = (g_1, \dots, g_m)$ of $n\times n$ reversible gates. The gates are applied in the order of the sequence (i.e., the gate $g_1$ is applied first). For a gate $g$ let $\pi_g$ denote the permutation of $\F^n$ realised by $g$. The circuit $C$ \emph{realises} the reversible function
\[
  \pi=\pi_{g_m}\circ\cdots\circ\pi_{g_1};
\]
the order of composition is the reverse of the order of the gates, because $g_1$ is applied first. A circuit realising $\pi$ is also called a \emph{circuit of $\pi$}.
\end{definition}

Not all gate implementations have the same complexity; therefore, we use a measure that quantifies the cost of a given gate and, as a result, the cost of a circuit. In this paper we use the so-called quantum cost (QC): following \cite{Barenco1995}, the quantum cost of a gate is the number of elementary quantum gates (single-qubit gates and two-qubit controlled gates, such as $\CNOT$ and the controlled square root of $\NOT$ and its inverse) in its realisation.

When a Toffoli gate $\Toff_3$ is accompanied by an appropriate $\CNOT$ gate, the pair can be realised with $4$ elementary quantum gates instead of $1+5$ \cite{Maslov2003}. Such a composition is called a Peres gate \cite{Peres1985}.

\begin{definition}[Peres gate]\label{def:peres_gate}
  Let $l_1,l_2,t$ be three distinct lines. The \emph{Peres gate} $\Per(l_1,l_2;t)$ is the mapping
  $\F^n\to\F^n$ that replaces $x_{l_2}$ by $x_{l_1}\oplus x_{l_2}$ and $x_t$ by $x_t\oplus(x_{l_1}\wedge x_{l_2})$ and
  leaves all other bits unchanged \cite{Szyprowski2011}. It is realised by the circuit
  $\bigl(\Toff_3(l_1,l_2;t),\ \CNOT(l_1;l_2)\bigr)$, i.e.\ $\Per(l_1,l_2;t)=\CNOT(l_1;l_2)\circ\Toff_3(l_1,l_2;t)$. The
  \emph{inverse Peres gate} $\Per^{-1}(l_1,l_2;t)$ is its inverse mapping; it is realised by the circuit
  $\bigl(\CNOT(l_1;l_2),\ \Toff_3(l_1,l_2;t)\bigr)$, i.e.\ $\Per^{-1}(l_1,l_2;t)=\Toff_3(l_1,l_2;t)\circ\CNOT(l_1;l_2)$.
\end{definition}

\begin{definition}[Gate library]\label{def:library}
The \emph{gate library} on $n$ lines consists of all Toffoli gates $\Toff_k(l_1,\dots,l_{k-1};t)$, $1\le k\le n$, and
all Peres gates $\Per(l_1,l_2;t)$ and inverse Peres gates $\Per^{-1}(l_1,l_2;t)$. Its elements are called
\emph{library gates}. From now on, every circuit consists of library gates.
\end{definition}

According to the literature, all library gates have assigned quantum costs, presented in Table~\ref{tab:qcosts}.

\begin{table}[ht]
\centering
\begin{tabular}{cc}
\toprule
Gate& QC \cite{Barenco1995,Maslov2003,Hung2006}\\
\midrule
$\NOT$ & $1$ \\
$\CNOT$  & $1$ \\
$\Toff_3$ & $5$ \\
$\Toff_k$ & $2^{k}-3$ for $k\geq3$\\
$\Per$ & $4$ \\
$\Per^{-1}$ & $4$\\
\bottomrule
\end{tabular}
\caption{Quantum costs (QC) of well-known gates}\label{tab:qcosts}
\end{table}

\begin{definition}[Quantum cost]\label{def:quantum_cost}
Each library gate $g$ is assigned the quantum cost $\cost(g)$ given in Table~\ref{tab:qcosts}.
The quantum cost of a circuit $C=(g_1,\dots,g_m)$ is $\cost(C):=\sum_{i=1}^{m}\cost(g_i)$.
The quantum cost of a reversible function $\pi$ is
\[
  \cost(\pi):=\min\{\cost(C) : C \text{ is a circuit realising } \pi\},
\]
and a circuit realising $\pi$ is \emph{optimal} if its cost equals $\cost(\pi)$.
\end{definition}
Thus the quantum cost of a gate or of a circuit is a fixed number, whereas a reversible function may be realised by many
circuits, and its quantum cost is the cost of an optimal one. In particular, $\cost(\Toff_k)=2^k-3$ ($k\ge 2$) is the
cost of the gate $\Toff_k$; the permutation realised by $\Toff_k$ has quantum cost at most $2^k-3$.

\begin{remark}[Origin of the cost values]
The values in Table~\ref{tab:qcosts} are the numbers of elementary quantum gates in known realisations of the gates. For $\NOT$, $\CNOT$, $\Toff_3$ and the Peres gate they are minimal within the library of elementary gates considered in \cite{Hung2006}. For $\Toff_k$ with $k\ge 4$, the value $2^{k}-3$ is the cost of the best known realisation without ancilla lines \cite{Barenco1995}; it is not known to be minimal. As is standard in reversible logic synthesis, the cost of a circuit is the sum of the costs of its gates.
\end{remark}

\begin{lemma}[Elementary properties of the quantum cost]\label{lem:cost}
For a permutation $\sigma$ of the lines $\{1,\dots,n\}$, let $P_\sigma$ be the reversible function that moves the
bit on line $j$ to line $\sigma(j)$, i.e.\ $P_\sigma(x)_{\sigma(j)}:=x_j$; clearly $P_{\sigma^{-1}}=P_\sigma^{-1}$.
For all reversible functions $\pi,\rho$ and every permutation $\sigma$ of the lines:
\begin{enumerate}
  \item[(i)] $\cost(\pi\rho)\le\cost(\pi)+\cost(\rho)$;
  \item[(ii)] $\cost(\pi^{-1})=\cost(\pi)$;
  \item[(iii)] $\cost(\rho^{-1}\pi\rho)\le\cost(\pi)+2\cost(\rho)$;
  \item[(iv)] $\cost(P_\sigma\pi P_{\sigma^{-1}})=\cost(\pi)$.
\end{enumerate}
\end{lemma}
\begin{proof}
(i) Concatenating an optimal circuit of $\rho$ and an optimal circuit of $\pi$, in the order given by the product $\pi\rho$, gives a circuit realising $\pi\rho$ of cost $\cost(\pi)+\cost(\rho)$; the minimum in Definition~\ref{def:quantum_cost} is at most this value.
(ii) Every library gate has an inverse in the library of the same cost: $\Toff_k(l_1,\dots,l_{k-1};t)$ is an involution, and $\Per(l_1,l_2;t)$ and
$\Per^{-1}(l_1,l_2;t)$ are inverse to each other. Reversing an optimal circuit of $\pi$ and replacing each gate by its
inverse gives a circuit of $\pi^{-1}$ of the same cost; hence $\cost(\pi^{-1})\le\cost(\pi)$, and applying this to
$\pi^{-1}$ gives equality.
(iii) follows from (i) and (ii).
(iv) For a library gate $g$, let $\sigma(g)$ be the gate obtained by renaming every line $l$ of $g$ (controls and
target) as $\sigma(l)$; it is a library gate of the same type and cost, and $\pi_{\sigma(g)}=P_\sigma\,\pi_g\,P_{\sigma^{-1}}$
by \eqref{eq:toff_gate} and Definition~\ref{def:peres_gate}. If $(g_1,\dots,g_m)$ is an optimal circuit of $\pi$, then
$(\sigma(g_1),\dots,\sigma(g_m))$ realises $P_\sigma\pi P_{\sigma^{-1}}$ and has the same cost, so
$\cost(P_\sigma\pi P_{\sigma^{-1}})\le\cost(\pi)$. Applying this to $\sigma^{-1}$ and $P_\sigma\pi P_{\sigma^{-1}}$ gives
the reverse inequality.
\end{proof}

\section{Main theorem and reduction}\label{sec:main}

\begin{definition}[Maximal Toffoli gate]\label{def:maximal}
A Toffoli gate on $n$ lines is called \emph{maximal} if it has $n-1$ control lines, i.e.\ it is a gate
$\Toff_n(l_1,\dots,l_{n-1};t)$.
\end{definition}

The \emph{sign} of a permutation $\rho$ of a finite set is $\sgn(\rho):=(-1)^r$, where $r$ is the number of factors in
any decomposition of $\rho$ into transpositions. It is well defined, i.e.\ independent of the decomposition, and
multiplicative: $\sgn(\rho\rho')=\sgn(\rho)\sgn(\rho')$ \cite{DummitFoote2004}. A permutation is \emph{even} if its
sign is $+1$ and \emph{odd} if its sign is $-1$.

\begin{lemma}[Parity of Toffoli gates]\label{lemma:parity_of_gates}
Let $1\le k\le n$. On $n$ lines, every Toffoli gate $\Toff_k$ is a product of $2^{n-k}$ disjoint transpositions of
$\F^n$, so $\sgn(\Toff_k)=(-1)^{2^{n-k}}$. Hence $\Toff_k$ is an even permutation if $k<n$, and a single
transposition, thus an odd permutation, if $k=n$.
\end{lemma}

\begin{proof}
By \eqref{eq:toff_gate}, $\Toff_k(l_1,\dots,l_{k-1};t)$ changes a row $x$ of the truth table if and only if
$x_{l_i}=1$ for all $i\in\{1,\dots,k-1\}$, and then it changes only the bit $x_t$. There are exactly $2^{n-k+1}$ such
rows. The gate exchanges each of them with the row that differs from it only in the bit $x_t$, which satisfies the same
condition, and leaves all other rows unchanged. These rows therefore form $2^{n-k}$ disjoint exchanged pairs, and
$2^{n-k}$ is odd if and only if $k=n$.
\end{proof}

\begin{remark}[Parity of the Peres gates]\label{rem:peres_parity}
By Definition~\ref{def:peres_gate}, $\Per^{\pm1}(l_1,l_2;t)$ is the product of $\Toff_3$ and $\CNOT=\Toff_2$, which
are products of $2^{n-3}$ and $2^{n-2}$ transpositions, respectively. Both numbers are even when $n\ge 4$; therefore
$\Per^{\pm1}$ is an even permutation on $n\ge 4$ lines. For $n=3$ the factor $\Toff_3$ is maximal and $\Per^{\pm1}$
is odd.
\end{remark}

A reversible function is \emph{affine} if it has the form $z\mapsto Lz\oplus b$ for an invertible $n\times n$ matrix $L$ over $\F$ and a
vector $b\in\F^n$. The gate $\NOT(t)$ is the affine map $z\mapsto z\oplus e_t$ and $\CNOT(l;t)$ is the linear map
$z\mapsto z\oplus z_le_t$, where $e_t$ denotes the row with $1$ on line $t$ only and $\mathrm{wt}(z)$ denotes the number of lines on which $z$ has the value $1$; hence every circuit of $\NOT$ and
$\CNOT$ gates realises an affine function.

\begin{lemma}[Transpositions and maximal gates]\label{lem:transp_maximal}
Let $n\ge 3$, let $x$ and $y$ be two distinct rows, and let $\tau_{x,y}$ be the transposition that exchanges the
entries in rows $x$ and $y$.
\begin{enumerate}
  \item[(i)] There are a line $t$ and a circuit $W$ of at most $n-1$ $\CNOT$ gates followed by at most $n-1$ $\NOT$
  gates such that $\tau_{x,y}=W^{-1}\,\Toff_n(\cdot;t)\,W$, where $\Toff_n(\cdot;t)$ denotes the maximal gate with target
  $t$. In particular $\cost(\tau_{x,y})\le 2^n-3+4(n-1)$.
  \item[(ii)] If $x\oplus y=e_t$, the $\CNOT$ gates in (i) are not needed: $\tau_{x,y}=X_a\,\Toff_n(\cdot;t)\,X_a$, where,
  for a row $a$ with $a_t=0$, $X_a$ denotes the circuit of the $\NOT$ gates on the lines $j$ with $a_j=1$ (at most $n-1$
  gates). If $\mathrm{wt}(x\oplus y)\ge 2$, no circuit consisting of
  $\NOT$ gates and a single maximal gate realises $\tau_{x,y}$.
  \item[(iii)] Let $n\ge 4$. If $\tau_{x,y}=U\,\Toff_n(\cdot;t)\,V$ with $U,V$ affine, then $V=U^{-1}$.
\end{enumerate}
\end{lemma}

\begin{proof}
(i) Put $d:=x\oplus y\ne 0$ and choose a line $t$ with $d_t=1$. For every line $j\ne t$ with $d_j=1$ apply
$\CNOT(t;j)$; call the resulting linear map $\lambda$. Exactly one of $x,y$ has the value $1$ on line $t$, so each of
these gates flips bit $j$ in exactly one of the two current images, and $\lambda(x)\oplus\lambda(y)=e_t$. Next, let
$X_a$ be the $\NOT$ gates on those lines $j\ne t$ on which $\lambda(x)$ has the value $0$, and put $W:=X_a\lambda$.
Then $W(x)$ and $W(y)$ have the value $1$ on all lines $j\ne t$ and differ on line $t$, so $\{W(x),W(y)\}$ is the pair
of rows exchanged by $\Toff_n(\cdot;t)$ (Lemma~\ref{lemma:parity_of_gates} with $k=n$). By
Remark~\ref{rem:conj_transposition}, $W^{-1}\Toff_n(\cdot;t)W=\tau_{x,y}$. The circuit $W$ has at most $\mathrm{wt}(d)-1\le
n-1$ $\CNOT$ and at most $n-1$ $\NOT$ gates, and $W^{-1}$ consists of the same gates in reverse order, which gives the
cost bound by Lemma~\ref{lem:cost}(i).

(ii) If $d=e_t$, the construction in (i) uses no $\CNOT$ gate. Conversely, the $\NOT$ gates before and after the
maximal gate compose to translations $z\mapsto z\oplus b$ and $z\mapsto z\oplus a$, so such a circuit realises
$z\mapsto\Toff_n(z\oplus b)\oplus a$. The maximal gate fixes $2^n-2$ rows; for each such row $w$, the row $z:=w\oplus b$
is mapped to $z\oplus a\oplus b$. Among these $2^n-2\ge 6$ rows $z$ at most two belong to $\{x,y\}$, so some
$z\notin\{x,y\}$ is mapped to $z\oplus a\oplus b$; if the circuit realises $\tau_{x,y}$, it fixes $z$, hence $a=b$. Then
the circuit realises $X_a\Toff_n(\cdot;t)X_a$, which exchanges two rows that differ only on line $t$. Hence
$\mathrm{wt}(x\oplus y)=1$.

(iii) From $\tau_{x,y}=U\Toff_n(\cdot;t)V$ we get $VU=\Toff_n(\cdot;t)\,\rho$ with $\rho:=U^{-1}\tau_{x,y}U$, a transposition
by Remark~\ref{rem:conj_transposition}. A product of two transpositions moves at most $4$ rows. On the other hand,
$VU$ is affine, $VU(z)=Lz\oplus b$, and its fixed rows are the solutions of $(L\oplus I)z=b$, which form either the
empty set or an affine subspace of $\F^n$. If $VU\ne\id$, this subspace is proper, so it has at most $2^{n-1}$ rows,
and $VU$ moves at least $2^{n-1}\ge 8$ rows for $n\ge 4$. Hence $VU=\id$.
\end{proof}

\begin{remark}[Necessity of the assumptions in (iii)]
The assumption $n\ge 4$ in (iii) is necessary. Let $n=3$ and use the binary encoding of the example above. Let $\tau_{4,5}$ and $\tau_{0,3}$ be the transpositions
that exchange the entries in rows $4,5$ and in rows $0,3$, respectively. Then $\Toff_3(1,2;3)\,\CNOT(1;3)=\tau_{4,5}$,
and one obtains decompositions $\tau_{0,3}=U\,\Toff_3(1,2;3)\,V$ with affine $U,V$ and $VU=\CNOT(1;3)\ne\id$; for example
$V=\CNOT(1;3)\,\CNOT(3;2)\,\NOT(1)$ and $U=\CNOT(3;2)\,\NOT(1)$ (written as compositions; $\NOT(1)$ is applied first in
each). Without the assumption that $U$ and $V$ are affine, (iii) fails for every $n$: for any two distinct rows $x,y$ and
the transposition $\tau_{x,y}$ that exchanges the entries in these rows, $U:=\id$ and $V:=\Toff_n(\cdot;t)\tau_{x,y}$
give $\tau_{x,y}=U\Toff_n(\cdot;t)V$ with $VU\ne\id$ whenever $\tau_{x,y}\ne\Toff_n(\cdot;t)$.
\end{remark}

\begin{lemma}[Parity and maximal gates]\label{lemma:parity_and_tmax}
Let $n\ge 4$ and let $\pi$ be an $n\times n$ reversible function. Every circuit realising $\pi$ contains an even number
of maximal gates if $\pi$ is an even permutation, and an odd number of maximal gates if $\pi$ is odd.
\end{lemma}

\begin{proof}
Let $C=(g_1,\dots,g_m)$ be a circuit realising $\pi$, built from the library gates $\Toff_k$, $1\le k\le n$, and
$\Per^{\pm1}$, and let $\pi_{g_i}$ be the permutation realised by the gate $g_i$
(Definition~\ref{def:rev_circuit}). By Lemma~\ref{lemma:parity_of_gates} and Remark~\ref{rem:peres_parity}, on
$n\ge 4$ lines $\sgn(\pi_{g_i})=-1$ if $g_i$ is a maximal gate and $\sgn(\pi_{g_i})=+1$ otherwise. Since the sign is
multiplicative,
\[
  \sgn(\pi)=\prod_{i=1}^{m}\sgn(\pi_{g_i})=(-1)^{N},
\]
where $N$ is the number of maximal gates in $C$.
\end{proof}

\begin{theorem}[Maximal gates in QC-optimal circuits]\label{thm:main}
Let $n\ge 4$ and let $\pi$ be an $n\times n$ reversible function. Every QC-optimal circuit realising $\pi$ contains
no maximal Toffoli gate if $\pi$ is even and exactly one maximal Toffoli gate if $\pi$ is odd.
\end{theorem}
Theorem~\ref{thm:main} is the main result of this paper. The rest of this section and
Sections~\ref{sec:constr}--\ref{sec:base} constitute its proof, which is completed at the end of
Section~\ref{sec:base}.

\begin{lemma}[Elimination of a pair of maximal gates]\label{lem:exchange}
Let $n\ge 4$. For a line $t$ let $\Toff_n(\cdot;t)$ denote the maximal gate with target $t$, whose control lines are
all the other lines, and let $\pi_{\Toff_n(\cdot;t)}$ be the permutation realised by it. Suppose that for every
line $t$ and every transposition $\tau$
\begin{equation}\label{eq:cond}
  \cost\bigl(\tau\,\pi_{\Toff_n(\cdot;t)}\bigr)<2^{n+1}-6.
\end{equation}
Then Theorem~\ref{thm:main} holds for this $n$.
\end{lemma}
\begin{proof}
Let $\pi$ be an $n\times n$ reversible function and let $C=(g_1,\dots,g_m)$ be a circuit realising $\pi$ in which
$g_i$ and $g_{i'}$, $i<i'$, are maximal gates. Let $\alpha$, $\beta$ and $\delta$ be the permutations realised by the
circuits $(g_1,\dots,g_{i-1})$, $(g_{i+1},\dots,g_{i'-1})$ and $(g_{i'+1},\dots,g_m)$, respectively (an empty circuit
realises $\id$), and let $\gamma:=\pi_{g_i}$ and $\gamma':=\pi_{g_{i'}}$ be the permutations realised by the two
maximal gates. By Definition~\ref{def:rev_circuit},
\[
  \pi=\delta\,\gamma'\,\beta\,\gamma\,\alpha .
\]
By Lemma~\ref{lemma:parity_of_gates} with $k=n$, $\gamma'$ is a transposition. Put
\[
  \tau_0:=\beta^{-1}\gamma'\beta,\qquad R:=\tau_0\,\gamma .
\]
By Remark~\ref{rem:conj_transposition}, $\tau_0$ is a transposition. Since $\gamma'\beta=\beta\tau_0$, we get
$\pi=\delta\,\beta\,R\,\alpha$. Let $t$ be the target line of $g_i$; then $\gamma=\pi_{\Toff_n(\cdot;t)}$, and
\eqref{eq:cond} applied to $t$ and $\tau_0$ gives $\cost(R)<2^{n+1}-6$.

Let $C_R$ be a circuit realising $R$ with $\cost(C_R)=\cost(R)$, and let $C'$ be the circuit consisting of
$g_1,\dots,g_{i-1}$, followed by $C_R$, followed by $g_{i+1},\dots,g_{i'-1}$, followed by $g_{i'+1},\dots,g_m$. By
Definition~\ref{def:rev_circuit}, $C'$ realises $\delta\,\beta\,R\,\alpha=\pi$. The cost of a circuit is the sum of the
costs of its gates (Definition~\ref{def:quantum_cost}), and each of the two maximal gates $g_i$, $g_{i'}$ costs $2^n-3$;
hence
\[
  \cost(C')=\cost(C)-2\,(2^n-3)+\cost(R)<\cost(C).
\]
Thus a circuit realising $\pi$ that contains two maximal gates is not optimal, so every optimal circuit of $\pi$
contains at most one maximal gate. By Lemma~\ref{lemma:parity_and_tmax}, it contains no maximal gate if $\pi$ is even
and exactly one if $\pi$ is odd.
\end{proof}

For $n\ge 6$, condition \eqref{eq:cond} is proved in Sections~\ref{sec:constr} and~\ref{sec:large-n}
(Proposition~\ref{prop:large-n}); for $n=4,5$ it is established by explicit circuits for all cases, each checked by an independent program
(Section~\ref{sec:base}).

\section{Products of two transpositions}\label{sec:constr}
Throughout Sections~\ref{sec:constr} and~\ref{sec:large-n} we assume $n\ge 4$.

The constructions of this section follow the idea used by Shende et al.~\cite[Lemmas~19--21]{Shende2003} to realise a
pair of disjoint transpositions: a conjugating circuit moves the rows in question to a standard position, where a fixed
gate with $n-2$ control lines acts on them. What is new here is the bound on the quantum cost of every step, and the treatment of 3-cycles.

\begin{definition}[Double transpositions and 3-cycles]\label{def:flat}
Let $x,y,u,v$ be four distinct rows, and let $\tau_{x,y}$ and $\tau_{u,v}$ be the transpositions that exchange the
entries in rows $x,y$ and in rows $u,v$, respectively. The permutation $\tau_{x,y}\tau_{u,v}$ is called a
\emph{double transposition}; it is \emph{flat} if $x\oplus y=u\oplus v$, and \emph{skew} otherwise.

Let $x,y,u$ be three distinct rows, and let $\tau_{x,y}$ and $\tau_{y,u}$ be the transpositions that exchange the
entries in rows $x,y$ and in rows $y,u$, respectively. The permutation $\tau_{x,y}\tau_{y,u}$ is called a
\emph{3-cycle}; it maps $x\mapsto y$, $y\mapsto u$ and $u\mapsto x$, and leaves all other rows unchanged.
\end{definition}
Two transpositions that exchange disjoint pairs of rows commute, so $\tau_{x,y}\tau_{u,v}=\tau_{u,v}\tau_{x,y}$. The
condition $x\oplus y=u\oplus v$ is invariant under exchanging $x$ with $y$, $u$ with $v$, and the pair $\{x,y\}$ with
$\{u,v\}$; hence the distinction between flat and skew does not depend on how the double transposition is written. The
condition is equivalent to $v=x\oplus y\oplus u$, i.e.\ to $\{x,y,u,v\}$ being an affine plane of $\F^n$.

\begin{lemma}[Products of two transpositions]\label{lem:types}
Let $\tau$ and $\tau'$ be two distinct transpositions. Then $\tau\tau'$ is a 3-cycle, a flat double
transposition, or a skew double transposition.
\end{lemma}
\begin{proof}
Let $x,y$ be the two rows whose entries are exchanged by $\tau$, and $u,v$ the two rows whose entries are exchanged
by $\tau'$; thus $\tau=\tau_{x,y}$ and $\tau'=\tau_{u,v}$. Since $\tau\ne\tau'$, the pairs $\{x,y\}$ and $\{u,v\}$ are
different, so they have at most one common row.

If they have exactly one common row, then, since $\tau_{x,y}=\tau_{y,x}$ and $\tau_{u,v}=\tau_{v,u}$, we may name the
rows so that $y=u$. Then $x,y,v$ are distinct, $\tau\tau'=\tau_{x,y}\tau_{y,v}$, and this is a 3-cycle by
Definition~\ref{def:flat}.

If the pairs are disjoint, the rows $x,y,u,v$ are distinct, and $\tau\tau'=\tau_{x,y}\tau_{u,v}$ is a double
transposition, flat or skew, by Definition~\ref{def:flat}.
\end{proof}

\subsection{Normalisation of three rows}
For the constructions below we fix the four rows that have $1$ on lines $3,\dots,n$ and arbitrary values on lines $1,2$:
\begin{align*}
  p_{00}&:=(0,0,1,\dots,1), & p_{10}&:=(1,0,1,\dots,1),\\
  p_{01}&:=(0,1,1,\dots,1), & p_{11}&:=(1,1,1,\dots,1).
\end{align*}
Note that $p_{11}=p_{00}\oplus p_{10}\oplus p_{01}$.

\begin{lemma}[Affine normalisation of three rows]\label{lem:affine}
Let $x,y,u$ be three distinct rows. There is a circuit of at most $2n$ $\CNOT$ gates and at most $n$ $\NOT$ gates whose
permutation $\varphi$ satisfies
\begin{align*}
  \varphi(x)&=p_{00}, & \varphi(y)&=p_{10},\\
  \varphi(u)&=p_{01}, & \varphi(x\oplus y\oplus u)&=p_{11}.
\end{align*}
In particular $\cost(\varphi)\le 3n$.
\end{lemma}
\begin{proof}
The gate $\CNOT(l;t)$ is the linear map $z\mapsto z\oplus z_l e_t$ and the gate $\NOT(t)$ is the translation $z\mapsto
z\oplus e_t$. Put $d:=x\oplus y$ and $d':=x\oplus u$. They are nonzero and distinct, hence linearly independent over $\F$.

\emph{Step 1.} We construct a circuit of at most $n$ $\CNOT$ gates whose (linear) permutation $\lambda_1$ satisfies
$\lambda_1(d)=e_1$. If $d_1=0$, choose a line $l$ with $d_l=1$ and start with $\CNOT(l;1)$; the resulting vector has
first coordinate $1$. Then, for every line $l\ne 1$ on which the current image of $d$ has the value $1$, append
$\CNOT(1;l)$. Each such gate clears coordinate $l$ and changes no other coordinate, so at the end $d$ is mapped to $e_1$.

\emph{Step 2.} Put $d'':=\lambda_1(d')$. Since $\lambda_1$ is injective and $d'\notin\{0,d\}$, $d''\notin\{0,e_1\}$; so
$d''_l=1$ for some line $l\ge 2$. We construct a circuit of at most $n$ $\CNOT$ gates whose permutation $\lambda_2$
satisfies $\lambda_2(d'')=e_2$ and $\lambda_2(e_1)=e_1$. If $d''_2=0$, choose a line $l\ge 3$ with $d''_l=1$ and start
with $\CNOT(l;2)$. Then, for every line $l\ne 2$ (including $l=1$) on which the current image of $d''$ has the value
$1$, append $\CNOT(2;l)$. As in Step 1, $d''$ is mapped to $e_2$. Every gate of this step has its control on a line
$\ge 2$, where $e_1$ has the value $0$, so $e_1$ is fixed.

\emph{Step 3.} Let $\lambda:=\lambda_2\lambda_1$; it is linear and $\lambda(d)=e_1$, $\lambda(d')=e_2$. Put
$s:=p_{00}\oplus\lambda(x)$ and append $\NOT(l)$ for every line $l$ with $s_l=1$ (at most $n$ gates). The whole circuit
realises $\varphi(z)=\lambda(z)\oplus s$.

Then $\varphi(x)=p_{00}$, $\varphi(y)=\varphi(x)\oplus\lambda(d)=p_{00}\oplus e_1=p_{10}$, $\varphi(u)=p_{00}\oplus
e_2=p_{01}$, and $\varphi(x\oplus y\oplus u)=\lambda(x)\oplus\lambda(d)\oplus\lambda(d')\oplus s
=p_{00}\oplus e_1\oplus e_2=p_{11}$. The circuit has at most $2n$ $\CNOT$s and $n$ $\NOT$s, each of quantum cost $1$ (Table~\ref{tab:qcosts}), so its
quantum cost is at most $2n+n=3n$, which gives $\cost(\varphi)\le 3n$.
\end{proof}

\subsection{Three constructions}
Lemmas~\ref{lem:flat} and~\ref{lem:skew} use the Toffoli gate $\Toff_{n-1}(3,\dots,n;1)$, with control lines
$3,\dots,n$ and target line $1$. Let $D$ be the permutation realised by it. By \eqref{eq:toff_gate}, $D$ exchanges $z$
and $z\oplus e_1$ exactly when $z_3=\dots=z_n=1$, that is, when $z\in\{p_{00},p_{10},p_{01},p_{11}\}$, and leaves all
other rows unchanged. Let $\tau_{p_{00},p_{10}}$ and $\tau_{p_{01},p_{11}}$ be the transpositions that exchange the
entries in rows $p_{00},p_{10}$ and in rows $p_{01},p_{11}$, respectively. Since $p_{10}=p_{00}\oplus e_1$ and
$p_{11}=p_{01}\oplus e_1$,
\begin{equation}\label{eq:D}
  D=\tau_{p_{00},p_{10}}\,\tau_{p_{01},p_{11}},\qquad \cost(D)\le\cost(\Toff_{n-1}).
\end{equation}
In particular $D$ is a flat double transposition, because $p_{00}\oplus p_{10}=e_1=p_{01}\oplus p_{11}$.

\begin{lemma}[Cost of a flat double transposition]\label{lem:flat}
Let $x,y,u,v$ be four distinct rows with $x\oplus y=u\oplus v$, let $\tau_{x,y}$ and $\tau_{u,v}$ be the
transpositions that exchange the entries in rows $x,y$ and in rows $u,v$, respectively, and let
$Q:=\tau_{x,y}\tau_{u,v}$ be the corresponding flat double transposition. Then $\cost(Q)\le\cost(\Toff_{n-1})+6n$.
\end{lemma}
\begin{proof}
Since $x\oplus y=u\oplus v$, we have $v=x\oplus y\oplus u$. Let $\varphi$ be the permutation of
Lemma~\ref{lem:affine} for $x,y,u$; it maps $x,y,u,v$ to $p_{00},p_{10},p_{01},p_{11}$, respectively. By
Remark~\ref{rem:conj_transposition} (applied with $\beta=\varphi^{-1}$ to each factor),
\[
  \varphi Q\varphi^{-1}=\bigl(\varphi\tau_{x,y}\varphi^{-1}\bigr)\bigl(\varphi\tau_{u,v}\varphi^{-1}\bigr)
  =\tau_{p_{00},p_{10}}\,\tau_{p_{01},p_{11}}=D,
\]
i.e.\ $Q=\varphi^{-1}D\varphi$. By Lemma~\ref{lem:cost}(iii), \eqref{eq:D} and Lemma~\ref{lem:affine},
$\cost(Q)\le\cost(D)+2\cost(\varphi)\le\cost(\Toff_{n-1})+2\cdot 3n$.
\end{proof}

\begin{lemma}[Cost of a skew double transposition]\label{lem:skew}
Let $x,y,u,v$ be four distinct rows with $x\oplus y\ne u\oplus v$, let $\tau_{x,y}$ and $\tau_{u,v}$ be the
transpositions that exchange the entries in rows $x,y$ and in rows $u,v$, respectively, and let
$Q:=\tau_{x,y}\tau_{u,v}$ be the corresponding skew double transposition. Then
$\cost(Q)\le\cost(\Toff_{n-1})+8n+12$.
\end{lemma}
\begin{proof}
Let $\varphi$ be the permutation of Lemma~\ref{lem:affine} for $x,y,u$, and put $w:=\varphi(v)$. Since $\varphi$ is
injective, $w\notin\{p_{00},p_{10},p_{01}\}$; since $x\oplus y\ne u\oplus v$, we have $v\ne x\oplus y\oplus u$ and
hence $w\ne\varphi(x\oplus y\oplus u)=p_{11}$. The rows $p_{00},p_{10},p_{01},p_{11}$ are exactly the rows with value
$1$ on all lines $3,\dots,n$, so there is a line $j\ge 3$ with $w_j=0$.

Let $C_w$ be the circuit of the gates $\CNOT(j;l)$ for all lines $l\ne j$ with $w_l=0$, and let $\psi$ be the
permutation realised by the circuit
\[
  \bigl(\NOT(j),\ C_w,\ \NOT(j),\ \Toff_3(1,2;j)\bigr).
\]
We claim that $\psi$ fixes $p_{00},p_{10},p_{01}$ and maps $w$ to $p_{11}$.
Let $z\in\{p_{00},p_{10},p_{01}\}$. Then $z_j=1$; after the first $\NOT(j)$ line $j$ has value $0$, so no
$\CNOT(j;l)$ changes the row, and the second $\NOT(j)$ restores $z$. Since $z_1\wedge z_2=0$, the gate
$\Toff_3(1,2;j)$ does not change $z$. Now consider $w$. After the first $\NOT(j)$ line $j$ has value $1$, so every
$\CNOT(j;l)$ changes the value $0$ of $w$ on line $l$ into $1$; the row is then $(1,\dots,1)$. After the second
$\NOT(j)$ it is $p_{11}\oplus e_j$, which has value $1$ on lines $1$ and $2$, so $\Toff_3(1,2;j)$ maps it to $p_{11}$.

The circuit of $\psi$ has two $\NOT$s, at most $n-1$ $\CNOT$s and one gate $\Toff_3$, so
$\cost(\psi)\le n+1+\cost(\Toff_3)=n+6$; by Lemma~\ref{lem:cost}(i) and Lemma~\ref{lem:affine},
$\cost(\psi\varphi)\le 3n+n+6$. The permutation $\psi\varphi$ maps $x,y,u,v$ to $p_{00},p_{10},p_{01},p_{11}$,
respectively, so, as in the proof of Lemma~\ref{lem:flat}, $(\psi\varphi)Q(\psi\varphi)^{-1}=D$ and
$Q=(\psi\varphi)^{-1}D(\psi\varphi)$. By Lemma~\ref{lem:cost}(iii) and \eqref{eq:D},
\[
  \cost(Q)\le\cost(\Toff_{n-1})+2(3n+n+6)=\cost(\Toff_{n-1})+8n+12. \qedhere
\]
\end{proof}

\begin{lemma}[Cost of a 3-cycle]\label{lem:cycle}
Let $x,y,u$ be three distinct rows, let $\tau_{x,y}$ and $\tau_{y,u}$ be the transpositions that exchange the entries
in rows $x,y$ and in rows $y,u$, respectively, and let $Q:=\tau_{x,y}\tau_{y,u}$ be the corresponding 3-cycle. Then
$\cost(Q)\le 2\cost(\Toff_{n-1})+6n+18$.
\end{lemma}
\begin{proof}
\emph{An identity.} Let $q,q'$ be two distinct rows different from $x,y,u$, and let $\tau_{q,q'}$ be the transposition
that exchanges the entries in rows $q,q'$. The transpositions $\tau_{q,q'}$ and $\tau_{y,u}$ exchange disjoint pairs of
rows, so they commute, and $\tau_{q,q'}\tau_{q,q'}=\id$. Hence
\begin{equation}\label{eq:3cycle}
  \tau_{x,y}\tau_{y,u}=\bigl(\tau_{x,y}\tau_{q,q'}\bigr)\bigl(\tau_{y,u}\tau_{q,q'}\bigr),
\end{equation}
i.e.\ a 3-cycle is a product of two double transpositions.

\emph{The standard 3-cycle.} Let $\tau_{p_{00},p_{10}}$ and $\tau_{p_{10},p_{01}}$ be the transpositions that exchange
the entries in rows $p_{00},p_{10}$ and in rows $p_{10},p_{01}$, respectively, and let
$Q_0:=\tau_{p_{00},p_{10}}\tau_{p_{10},p_{01}}$. Put $q:=p_{00}\oplus e_3$ and $q':=q\oplus e_1$. Since
$q_3=q'_3=0$, the rows $q,q'$ differ from $p_{00},p_{10},p_{01}$; let $\tau_{q,q'}$ be the transposition that
exchanges the entries in rows $q,q'$. By \eqref{eq:3cycle} with $(x,y,u)=(p_{00},p_{10},p_{01})$,
\[
  Q_0=\bigl(\tau_{p_{00},p_{10}}\tau_{q,q'}\bigr)\bigl(\tau_{p_{10},p_{01}}\tau_{q,q'}\bigr).
\]
We realise the two factors.

Let $G_1$ be the permutation realised by the circuit $\bigl(\NOT(2),\ \Toff_{n-1}(2,4,\dots,n;1),\ \NOT(2)\bigr)$.
It exchanges $z$ and $z\oplus e_1$ exactly when $z_2=0$ and $z_4=\dots=z_n=1$, and leaves all other rows unchanged;
these rows are $p_{00},p_{10},q,q'$, and $p_{10}=p_{00}\oplus e_1$, $q'=q\oplus e_1$. Hence
$G_1=\tau_{p_{00},p_{10}}\tau_{q,q'}$. The circuit has quantum cost $\cost(\Toff_{n-1})+2$, so
$\cost(G_1)\le\cost(\Toff_{n-1})+2$.

Let $G_2$ be the permutation realised by the circuit $\bigl(\NOT(1),\ \Toff_3(1,3;2),\ \NOT(1)\bigr)$; then
$\cost(G_2)\le\cost(\Toff_3)+2=7$. It exchanges $z$ and $z\oplus e_2$ exactly when $z_1=0$ and $z_3=1$, and leaves all
other rows unchanged. Hence $G_2$ exchanges $p_{00}$ and $p_{01}$, does not change $p_{10}$ (since its first coordinate
is $1$), and does not change $q,q'$ (since $q_3=q'_3=0$). The circuit of $G_2$ read backwards with every gate replaced
by its inverse is the same circuit, so $G_2^{-1}=G_2$. By Remark~\ref{rem:conj_transposition}, applied to each factor
of $G_1$,
\[
  G_2G_1G_2=G_2^{-1}G_1G_2=\tau_{p_{01},p_{10}}\tau_{q,q'}=\tau_{p_{10},p_{01}}\tau_{q,q'}.
\]
Therefore $Q_0=G_1\,(G_2G_1G_2)$, and by Lemma~\ref{lem:cost}(i) and (iii),
\begin{align*}
  \cost(Q_0)&\le\cost(G_1)+\bigl(\cost(G_1)+2\cost(G_2)\bigr)\\
            &\le 2\bigl(\cost(\Toff_{n-1})+2\bigr)+2\cdot 7=2\cost(\Toff_{n-1})+18.
\end{align*}

\emph{A general 3-cycle.} Let $\varphi$ be the permutation of Lemma~\ref{lem:affine} for $x,y,u$; it maps $x,y,u$ to
$p_{00},p_{10},p_{01}$, respectively. By Remark~\ref{rem:conj_transposition}, applied to each factor of $Q$,
$\varphi Q\varphi^{-1}=\tau_{p_{00},p_{10}}\tau_{p_{10},p_{01}}=Q_0$, i.e.\ $Q=\varphi^{-1}Q_0\varphi$. By
Lemma~\ref{lem:cost}(iii) and Lemma~\ref{lem:affine},
\[
  \cost(Q)\le\cost(Q_0)+2\cost(\varphi)\le 2\cost(\Toff_{n-1})+18+6n. \qedhere
\]
\end{proof}

\section{The cost condition for $n\ge 6$}\label{sec:large-n}

\begin{proposition}[Condition \eqref{eq:cond} for $n\ge 6$]\label{prop:large-n}
Let $n\ge 6$. For any two distinct transpositions $\tau$ and $\tau'$, $\cost(\tau\tau')<2\cost(\Toff_n)$. In particular
\eqref{eq:cond} holds.
\end{proposition}
\begin{proof}
By Table~\ref{tab:qcosts}, $\cost(\Toff_n)=2^n-3$ and $\cost(\Toff_{n-1})=2^{n-1}-3$, so $2\cost(\Toff_n)=2^{n+1}-6$. By Lemma~\ref{lem:types} it suffices
to show that the bounds of Lemmas~\ref{lem:flat}, \ref{lem:skew} and~\ref{lem:cycle} are smaller than $2^{n+1}-6$:
\begin{align*}
  \text{3-cycle:}\ & 2(2^{n-1}-3)+6n+18<2^{n+1}-6\\ &\iff 6n+18<2^n,\\
  \text{skew:}\    & 2^{n-1}-3+8n+12<2^{n+1}-6\\ &\iff 8n+15<3\cdot2^{n-1},\\
  \text{flat:}\    & 2^{n-1}-3+6n<2^{n+1}-6\\ &\iff 6n+3<3\cdot2^{n-1}.
\end{align*}
We prove $6n+18<2^n$ for all $n\ge 6$ by induction on $n$. For $n=6$ it reads $54<64$. If it holds for some
$n\ge 6$, then $2^{n+1}=2\cdot 2^n>12n+36>6(n+1)+18$, so it holds for $n+1$. Hence, by induction, it holds for all
$n\ge 6$. Multiplying it by $3/2$ gives $3\cdot2^{n-1}>9n+27$, and $9n+27$ exceeds both $8n+15$ and $6n+3$; so the
other two inequalities hold as well.

Finally, let $t$ be a line and $\tau$ a transposition. The permutation $\pi_{\Toff_n(\cdot;t)}$ is a transposition
(Lemma~\ref{lemma:parity_of_gates} with $k=n$). If $\tau=\pi_{\Toff_n(\cdot;t)}$, then
$\cost\bigl(\tau\,\pi_{\Toff_n(\cdot;t)}\bigr)=\cost(\id)=0$; otherwise $\tau\,\pi_{\Toff_n(\cdot;t)}$ is a product of
two distinct transpositions and the first part applies. Hence \eqref{eq:cond} holds.
\end{proof}

\section{The base cases $n=4$ and $n=5$}\label{sec:base}
For $n=4,5$ the bounds of Section~\ref{sec:constr} are too weak: for 3-cycles they give
$2\cost(\Toff_{n-1})+6n+18=52$ and $74$, whereas $2\cost(\Toff_n)=26$ and $58$. Condition \eqref{eq:cond} is therefore
established by explicit circuits for all cases, each checked by an independent program. Let $\gamma$ be a
transposition realised by a maximal Toffoli gate and let $\tau$ be a transposition. If $\tau=\gamma$, then
$\tau\gamma=\id$ and \eqref{eq:cond} holds trivially. For every such $\gamma$ and every transposition $\tau\ne\gamma$
we exhibit a circuit that realises $\tau\gamma$ and has quantum cost less than $2\cost(\Toff_n)$. There are
$n$ such $\gamma$, one for each target line, and $\binom{2^n}{2}-1$ such $\tau$, that is, $4\cdot119=476$ pairs for $n=4$ and
$5\cdot495=2475$ pairs for $n=5$; no symmetry reduction is used.

\textbf{Construction of the circuits.} By Lemma~\ref{lem:types}, $\tau\gamma$ is a double transposition or a 3-cycle.
By Lemma~\ref{lemma:parity_of_gates}, a gate $g=\Toff_{n-1}(l_1,\dots,l_{n-2};t)$ realises a double transposition
$\pi_g$. A double transposition $\tau_{x,y}\tau_{u,v}$ is realised as $\eta^{-1}\pi_g\,\eta$, where $\eta$ is the
permutation realised by a circuit without maximal gates that maps the pairs $\{x,y\}$ and $\{u,v\}$ onto the two pairs
of rows exchanged by $\pi_g$; the gate $g$ and the circuit of $\eta$ are chosen to minimise $\cost(g)+2\cost(\eta)$. A
3-cycle is realised in two stages. First, for every gate $g=\Toff_{n-1}(l_1,\dots,l_{n-2};t)$, with
$\pi_g=\tau_{x,y}\tau_{q,q'}$, and every row $u\notin\{x,y,q,q'\}$, the 3-cycle $\tau_{x,y}\tau_{y,u}$ is, by
\eqref{eq:3cycle}, the product $\pi_g\,(\tau_{y,u}\tau_{q,q'})$; it is realised by a circuit of the double
transposition $\tau_{y,u}\tau_{q,q'}$ obtained as above, followed by the gate $g$. Second, a general 3-cycle $Q$ is
realised as $\theta^{-1}K\theta$, where $K$ is one of the 3-cycles of the first stage and $\theta$ maps the three rows
moved by $Q$ onto the three rows moved by $K$ in the same cyclic order; of this circuit and the reversed circuit
obtained in the same way for $Q^{-1}$, with every gate replaced by its inverse, the cheaper one is taken. The circuits
of $\eta$ and $\theta$ are shortest paths, computed by Dijkstra's algorithm, in the graph whose vertices are ordered
$4$-tuples (resp.\ $3$-tuples) of distinct rows and whose edges are the library gates without maximal gates, weighted
by their quantum cost. The way in which the circuits were found plays no role in the proof; only the circuits do.

\textbf{Certificates.} The circuits are publicly available on Zenodo \cite{MaxToffoliCertificates2026},
doi:\,10.5281/zenodo.25014006, in the archive, files \path{n4_certificates.csv} and \path{n5_certificates.csv}. Each line
starts with the maximal gate realising $\gamma$, for example \texttt{TOFF(1,2,3;4)}. It then
lists the two rows exchanged by $\gamma$ and the two rows exchanged by $\tau$ (each row as the bit string
$x_1x_2\dots x_n$), then the cost and the gates of the circuit in
the order $g_1,\dots,g_m$, written \texttt{NOT($t$)}, \texttt{CNOT($l$;$t$)},
\texttt{TOFF($l_1$,\dots,$l_{k-1}$;$t$)} $=\Toff_k(l_1,\dots,l_{k-1};t)$,
\texttt{PERES($l$,$l'$;$t$)} $=\Per(l,l';t)$ and \texttt{PERESI($l$,$l'$;$t$)} $=\Per^{-1}(l,l';t)$.
The stand-alone program \path{verify_certificates.py}, which uses only the Python standard library and shares no code
with the program that produced the circuits, checks every certificate: it simulates the circuit on all $2^n$ rows and
compares the result with $\tau\gamma$, recomputes the cost from Table~\ref{tab:qcosts}, checks that the cost is less
than $2\cost(\Toff_n)$ and that no gate has $n-1$ controls, and checks that every pair $(\gamma,\tau)$ is present. The
largest costs are given in Table~\ref{tab:base}.

\begin{table}[ht]
\centering
\begin{tabular}{cccc}
\toprule
$n$ & double transpositions & 3-cycles & $2\cost(\Toff_n)$\\
\midrule
$4$ & $21$ & $24$ & $26$\\
$5$ & $33$ & $42$ & $58$\\
\bottomrule
\end{tabular}
\caption{Largest quantum cost of the certified circuits of $\tau\gamma$}\label{tab:base}
\end{table}
Hence \eqref{eq:cond} holds for $n=4$ and $n=5$.

\begin{proof}[Proof of Theorem~\ref{thm:main}]
Let $n\ge 4$. By Lemma~\ref{lem:exchange} it suffices to show that \eqref{eq:cond} holds for this $n$. For $n\ge 6$
this is Proposition~\ref{prop:large-n}; for $n=4$ and $n=5$ it was shown above.
\end{proof}

\section{Large non-maximal gates}\label{sec:large-gates}
A non-maximal Toffoli gate $\Toff_k$, $k\le n-1$, leaves at least one line unused; such a line can serve as temporary
storage and be restored afterwards (Barenco et al.~\cite{Barenco1995}, Lemma~7.3). We need the following special case.

\begin{lemma}[Toffoli gate with a borrowed line]\label{lem:borrow}
Let $6\le k\le n-1$, let $l_1,\dots,l_{k-1}$ be pairwise distinct lines, let $t$ be a line different from them, and let
$h$ be a line different from $l_1,\dots,l_{k-1},t$. Consider the gates
\[
  H_1:=\Toff_{k-2}(l_1,\dots,l_{k-3};h),\qquad H_2:=\Toff_4(l_{k-2},l_{k-1},h;t).
\]
Then the circuit $(H_2,H_1,H_2,H_1)$ realises the same permutation as the gate $\Toff_k(l_1,\dots,l_{k-1};t)$, and its
quantum cost $2^{k-1}+20$ is smaller than the quantum cost $2^k-3$ of this gate.
\end{lemma}
\begin{proof}
Let $x^{(0)}$ be a row and let $x^{(1)},\dots,x^{(4)}$ be the rows after the first, \dots, fourth gate of the circuit
$(H_2,H_1,H_2,H_1)$. No gate of the circuit has its target on one of the lines $l_1,\dots,l_{k-1}$, so the values on
these lines do not change; put
\[
  c_1:=x^{(0)}_{l_1}\wedge\cdots\wedge x^{(0)}_{l_{k-3}},\qquad c_2:=x^{(0)}_{l_{k-2}}\wedge x^{(0)}_{l_{k-1}}.
\]
By \eqref{eq:toff_gate}, only the lines $t$ and $h$ change:
\begin{align*}
  x^{(1)}_t&=x^{(0)}_t\oplus\bigl(c_2\wedge x^{(0)}_h\bigr),\\
  x^{(2)}_h&=x^{(0)}_h\oplus c_1,\\
  x^{(3)}_t&=x^{(1)}_t\oplus\bigl(c_2\wedge x^{(2)}_h\bigr)=x^{(0)}_t\oplus(c_1\wedge c_2),\\
  x^{(4)}_h&=x^{(2)}_h\oplus c_1=x^{(0)}_h.
\end{align*}
Thus $x^{(4)}$ differs from $x^{(0)}$ only on line $t$, where $x^{(4)}_t=x^{(0)}_t\oplus(c_1\wedge c_2)$, and
$c_1\wedge c_2=x^{(0)}_{l_1}\wedge\cdots\wedge x^{(0)}_{l_{k-1}}$; by \eqref{eq:toff_gate} this is the image of
$x^{(0)}$ under $\Toff_k(l_1,\dots,l_{k-1};t)$. By Table~\ref{tab:qcosts}, the circuit has quantum cost
$2\cost(\Toff_{k-2})+2\cost(\Toff_4)=2(2^{k-2}-3)+2\cdot 13=2^{k-1}+20$, and $2^{k-1}+20<2^k-3$ if and only if
$2^{k-1}>23$, i.e.\ $k\ge 6$.
\end{proof}

\begin{theorem}[Large non-maximal gates for $n\ge 7$]\label{thm:large}
Let $n\ge 7$. No circuit on $n$ lines that is optimal with respect to the quantum cost $\cost$ contains a Toffoli gate
$\Toff_k$ with $6\le k\le n-1$.
\end{theorem}
\begin{proof}
Let $C$ be a circuit that contains a gate $\Toff_k(l_1,\dots,l_{k-1};t)$ with $6\le k\le n-1$. The gate acts on
$k\le n-1$ lines, so there is a line $h$ different from $l_1,\dots,l_{k-1},t$. Replacing the gate by the circuit
$(H_2,H_1,H_2,H_1)$ of Lemma~\ref{lem:borrow} gives a circuit that realises the same permutation as $C$ and whose
quantum cost is smaller by $(2^k-3)-(2^{k-1}+20)=2^{k-1}-23>0$. Hence $C$ is not optimal.
\end{proof}

\begin{corollary}[Gates of QC-optimal circuits]
Let $n\ge 4$. A circuit on $n$ lines that is optimal with respect to the quantum cost $\cost$ consists of the gates
$\Per^{\pm1}$ and Toffoli gates $\Toff_k$ with $k\le\min(5,n-1)$ (including $\NOT=\Toff_1$ and $\CNOT=\Toff_2$),
together with at most one maximal gate, which is present if and only if the realised permutation is odd.
\end{corollary}
\begin{proof}
This follows from Theorem~\ref{thm:main} and, for $n\ge 7$, Theorem~\ref{thm:large}; for $n\le 6$ every non-maximal
Toffoli gate $\Toff_k$ has $k\le n-1\le 5$.
\end{proof}
The bound $6$ in Lemma~\ref{lem:borrow} cannot be lowered with the same decomposition: for $k=5$ the circuit costs
$2\cost(\Toff_3)+2\cost(\Toff_4)=36>29=\cost(\Toff_5)$, and for $k=4$ (where $H_1=\Toff_2$ is a $\CNOT$) it costs
$2+26=28>13=\cost(\Toff_4)$. Whether the gates $\Toff_4$ and $\Toff_5$ occur in optimal circuits for large $n$ is not
settled here.

\section{Remarks}\label{sec:remarks}
\begin{remark}[Other cost measures]
Theorem~\ref{thm:main} remains true if the quantum costs of some non-maximal gates are lowered, while the cost $2^n-3$
of the maximal gates is kept and the new costs still satisfy Lemma~\ref{lem:cost}(ii) and (iv) (equal cost of a gate
and its inverse, invariance under relabelling the lines). Indeed, no circuit becomes more expensive, so for every line
$t$ and every transposition $\tau$ the cost $\cost\bigl(\tau\,\pi_{\Toff_n(\cdot;t)}\bigr)$ does not increase and
\eqref{eq:cond} still holds; Lemmas~\ref{lemma:parity_and_tmax} and~\ref{lem:exchange} do not depend on the costs of the
non-maximal gates. For example, one may assign to $\Toff_k$, $6\le k\le n-1$, the cost $2^{k-1}+20$ of the circuit of
Lemma~\ref{lem:borrow}. This changes the costs only for $n\ge 7$, because Lemma~\ref{lem:borrow} requires
$6\le k\le n-1$.
\end{remark}

\begin{remark}[Dependence on the cost measure]
The theorem depends on the maximal gate being much more expensive than all other gates; in QC the difference
$\cost(\Toff_n)-\cost(\Toff_{n-1})=2^{n-1}$ between the costs of the two gates doubles with every additional line.

\emph{Gate count.} If every gate has cost $1$, the statement is false. Consider the two maximal gates
$\Toff_n(1,\dots,n-1;n)$ and $\Toff_n(2,\dots,n;1)$, and put $x:=(1,\dots,1,0)$, $y:=(1,\dots,1)$ and $u:=(0,1,\dots,1)$.
By \eqref{eq:toff_gate}, the first gate realises the transposition $\tau_{x,y}$ that exchanges the entries in rows
$x,y$, and the second gate realises the transposition $\tau_{y,u}$ that exchanges the entries in rows $y,u$. Hence the
circuit $\bigl(\Toff_n(2,\dots,n;1),\ \Toff_n(1,\dots,n-1;n)\bigr)$ realises the 3-cycle $\tau_{x,y}\tau_{y,u}$
(Definition~\ref{def:flat}). A 3-cycle is not the identity, and it is not realised by a single library gate: every
Toffoli gate realises an involution, whereas a 3-cycle is not an involution, and $\Per^{\pm1}$ moves at least
$2^{n-1}>3$ rows. Hence the 3-cycle has gate count exactly $2$, and the circuit consisting of these two maximal gates is
optimal.

\emph{T-count.} For $n\ge 4$ every ancilla-free Clifford$+T$ circuit on $n$ qubits realises a unitary operator of
determinant $1$ \cite{GilesSelinger2013}. A maximal Toffoli gate, viewed as a permutation matrix on $2^n$ basis states, has
determinant $-1$. Therefore it has no exact Clifford$+T$ realisation without an additional line, and on $n+1$ lines it
is no longer an odd permutation, so the parity argument of Lemma~\ref{lemma:parity_and_tmax} is not available. For
this reason the theorem is stated for the quantum cost only; whether an analogous statement holds for cost measures
used for fault-tolerant circuits, such as the T-count or the T-depth, is an open question. We only note that a circuit
without maximal gates consists of operators of determinant $1$ with entries $0$ and $1$, each of which has an exact
ancilla-free Clifford$+T$ realisation \cite{GilesSelinger2013}; by Theorem~\ref{thm:main} this applies to every
optimal circuit of an even function.
\end{remark}

\begin{remark}[Sharpness of the constants]
The constants of Section~\ref{sec:constr} are far from optimal. For $n=5$ the constructions give $2\cost(\Toff_4)+48=74$
(3-cycle) and $\cost(\Toff_4)+52=65$ (skew), both above $2\cost(\Toff_5)=58$, while the circuits of
Section~\ref{sec:base} cost at most $42$; this is why the cases $n=4,5$ are settled by explicit circuits for all cases. The circuits of
Section~\ref{sec:base} are not claimed to be optimal either: for $n=4$
an A* search among circuits without maximal gates finds circuits of cost at most $22$, where Table~\ref{tab:base}
gives $24$. For $n\ge 7$, Lemma~\ref{lem:borrow} shows that the permutation $D$ of \eqref{eq:D} satisfies
$\cost(D)\le 2^{n-2}+20$, which is less than $\cost(\Toff_{n-1})=2^{n-1}-3$, so the actual margin in \eqref{eq:cond} is
larger than the one obtained in Section~\ref{sec:large-n}.
\end{remark}

\section{Conclusions}\label{sec:conclusions}

We have shown that, for every number of lines $n\ge 4$, a circuit that is optimal with respect to the quantum cost
never contains more maximal Toffoli gates than the parity of the realised function requires: none for an even function
and exactly one for an odd function. Parity together with the result of Shende et al.~\cite{Shende2003} guarantees only that some circuit with this
property exists; the
theorem states that every optimal circuit has it. The proof reduces the question to the cost of a product of two
transpositions, which is bounded by explicit constructions for $n\ge 6$ and, for $n=4$ and $n=5$, by explicit circuits for all
cases, each checked by an independent program. For $n\ge 7$ we have also excluded non-maximal Toffoli gates with more than four
control lines. Thus a QC-optimal circuit on $n$ lines consists of $\NOT$, $\CNOT$, Peres gates and Toffoli gates with at
most four control lines, together with at most one maximal gate.

These results have a direct use in exact synthesis. An exact search may discard every partial circuit with two maximal
gates, and, for $n\ge 7$, every circuit with a Toffoli gate with five to $n-2$ control lines, without losing an optimal
solution.

Two questions remain open. The library considered here contains Toffoli gates with positive control lines only; it
remains to be checked whether the theorem extends to libraries with mixed-polarity gates, i.e.\ Toffoli and Peres gates
with both positive and negative control lines, whose costs depend on the chosen realisation. Moreover, the result
depends on the cost measure: it is false for the gate count, and cost measures used for fault-tolerant circuits, such
as the T-count or the T-depth, require a separate analysis.

\bibliography{revbibl}
\bibliographystyle{plain}

\end{document}